\documentclass[fleqn,usenatbib]{mnras}

\usepackage{newtxtext,newtxmath}

\usepackage[T1]{fontenc}

\DeclareRobustCommand{\VAN}[3]{#2}
\let\VANthebibliography\thebibliography
\def\thebibliography{\DeclareRobustCommand{\VAN}[3]{##3}\VANthebibliography}

\usepackage{graphicx}	
\usepackage{amsmath}	

\makeatletter
\let\@journal\@empty
\makeatother

\makeatletter
\def\@oddfoot{\hfil}
\def\@evenfoot{\hfil}
\def\@oddhead{\hfil}
\def\@evenhead{\hfil}
\makeatother

\title[Rotational Excitation of HCCNCH$^{+}$ in Collisions with Helium]{Rotational Excitation of HCCNCH$^{+}$ in Collisions with Helium: Potential Energy Surface, Scattering Calculations, and Radiative Transfer}

\author[L. M. Tian et  al.]{
	Liman Tian$^{1}$,
	Ziyu Xiang$^{1}$,
	Tong Sun$^{1}$,
	Chuangang Ning$^{2}$
	and Xiaolin Chen$^{1}$\thanks{E-mail: chenxl13@zafu.edu.cn}
	\\
$^{1}$College of Optical, Mechanical and Electrical Engineering (College of Intelligent Equipment Engineering), Zhejiang A\&F University, Hangzhou ,311300, PR China\\
$^{2}$Department of Physics, Tsinghua University, Beijing 100084, PR China\\
}

\date{Accepted XXX. Received YYY; in original form ZZZ}

\pubyear{2026}
\begin{document}
\label{firstpage}
\pagerange{\pageref{firstpage}--\pageref{lastpage}}
\maketitle


\begin{abstract}
Four rotational lines of protonated isocyanoacetylene, $\mathrm{HC_2NCH^+}$ ($\mathrm{HCCNCH^+}$), have recently been identified toward the cold dark cloud TMC-1, calling for molecule-specific collisional data for non-LTE analyses. We construct a two-dimensional potential energy surface (PES) for $\mathrm{HC_2NCH^+}$--He at the CCSD(T)-F12A/aug-cc-pVTZ level within a rigid-rotor approximation. The global minimum lies in a collinear geometry near $R = 5.01$~\AA{} and $\theta = 180^\circ$, with a well depth of about $147.07~\mathrm{cm^{-1}}$, and the Legendre expansion shows a strong $\lambda = 2$ anisotropy. Rotationally inelastic scattering is treated with the quantum close-coupling method, and the resulting cross sections are thermally averaged to obtain state-to-state rate coefficients between $3$ and $60$~K for levels up to $j = 16$.  For the transitions considered here, $\Delta j = +1$ excitation dominates at the lowest temperatures, while $\Delta j = +2$ becomes favoured with rising temperature; the corresponding de-excitation rates maintain a clear $\Delta j = -2$ propensity over the whole temperature range. Using approximate $\mathrm{H_2}$ rates obtained from polarizability and reduced-mass scaling, we model the four observed transitions ($4\to3$, $5\to4$, $9\to8$, and $10\to9$) with RADEX. The lower-$j$ lines can show superthermal excitation at intermediate densities, whereas the higher-$j$ lines approach the kinetic temperature more gradually. These calculations offer a first molecular-collision basis for interpreting $\mathrm{HC_2NCH^+}$ emission in cold clouds, although quantitative applications still depend on dedicated $\mathrm{H_2}$ scattering data and refined input checks.
\end{abstract}




\section{Introduction}

Nitrogen-bearing carbon-chain molecules are widespread in the interstellar medium (ISM) and provide valuable insights into the chemical evolution of cold molecular clouds. Among them, the cyanopolyynes ($\mathrm{HC}_{2n+1}\mathrm{N}$) constitute a representative family of linear carbon-chain molecules, with $\mathrm{HC}_3\mathrm{N}$, $\mathrm{HC}_5\mathrm{N}$, $\mathrm{HC}_7\mathrm{N}$, $\mathrm{HC}_9\mathrm{N}$, and $\mathrm{HC}_{11}\mathrm{N}$ having been identified in interstellar space \citep{turner1971,avery1976,kroto1978,broten1978,bell1997}. In addition to these stable cyanopolyynes, several of their metastable isomers have also been detected. For example, HCCNC and HNCCC, two isomers of cyanoacetylene ($\mathrm{HC}_3\mathrm{N}$), were first identified toward the Taurus molecular cloud TMC-1 in 1992 \citep{kawaguchi1992a, kawaguchi1992b}. The subsequent detection of $\mathrm{HC}_4\mathrm{NC}$, an isomer of $\mathrm{HC}_5\mathrm{N}$, extended the family of known interstellar isocyanopolyynes \citep{cernicharo2020, xue2020}. The coexistence of chemically distinct isomers with closely related molecular structures provides important constraints on the formation pathways of carbon-chain molecules in interstellar environments.

The protonated counterparts of cyanopolyynes have also attracted considerable attention. Protonated cyanoacetylene, $\mathrm{HC}_3\mathrm{NH}^+$, was first identified in TMC-1 by \citet{kawaguchi1994}, followed by astronomical reports of $\mathrm{HC}_5\mathrm{NH}^+$ and $\mathrm{HC}_7\mathrm{NH}^+$ by \citet{marcelino2020} and \citet{cabezas2022}, respectively. These molecular ions participate in proton-transfer and dissociative recombination reactions, and their abundances relative to those of their neutral counterparts provide constraints on chemical reaction networks at low temperatures. Compared with the protonated forms of stable cyanopolyynes, however, the protonated counterparts of their metastable isomers have received relatively little attention.

\citet{agundez2022} identified protonated isocyanoacetylene ($\mathrm{HCCNCH}^+$) in TMC-1 using observations made with the Yebes 40 m and IRAM 30 m radio telescopes. This discovery represented the first identification of a protonated metastable molecular isomer in a cold dense cloud. The assignment was based on four rotational transitions, $j=4\rightarrow3$, $5\rightarrow4$, $9\rightarrow8$, and $10\rightarrow9$, supported by high-level \textit{ab initio} calculations of the spectroscopic constants. A rotational diagram analysis yielded a rotational temperature of $7.2\pm0.8$ K and a column density of $(4.0\pm1.0)\times10^{10}\ \mathrm{cm}^{-2}$. Subsequent large velocity gradient (LVG) modeling at a kinetic temperature of 10 K reproduced the observed line intensities with an $\mathrm{H}_2$ volume density of $4\times10^4\ \mathrm{cm}^{-3}$ and an $\mathrm{HCCNCH}^+$ column density of $(3.0\pm0.5)\times10^{10}\ \mathrm{cm}^{-2}$, corresponding to an $\mathrm{HCCNCH}^+/\mathrm{HCCNC}$ abundance ratio of $0.010\pm0.002$ \citep{agundez2022}.

A reliable interpretation of these molecular emission lines requires an accurate description of the rotational level populations and collisional energy transfer between $\mathrm{HCCNCH}^+$ and the dominant constituents of the ISM. Collisional excitation studies have previously been performed for several protonated molecular ions, including $\mathrm{HCNH}^+$, $\mathrm{NCCNH}^+$, and $\mathrm{HC}_3\mathrm{NH}^+$ \citep{bop2018, al2021, bop2023}. However, owing to the lack of collision data specific to $\mathrm{HCCNCH}^+$, \citet{agundez2022} adopted the $\mathrm{NCCNH}^+$–He rate coefficients in their excitation analysis. Despite their similar linear geometries, these ions differ in their charge distributions, rotational energy spacings, and anisotropic interaction potentials, potentially leading to different collisional energy-transfer efficiencies and rotational transition propensities. Dedicated collisional calculations for $\mathrm{HCCNCH}^+$ are therefore needed to improve the reliability of its non-LTE excitation modeling.

In this work, we investigate rotational energy transfer in collisions between $\mathrm{HCCNCH}^+$ and He atoms. To reduce the computational complexity associated with explicit $\mathrm{H}_2$ collisions, He is selected as the collision partner, and the corresponding $\mathrm{H}_2$ rate coefficients are estimated through an approximate scaling procedure. Section 2 describes the construction of the two-dimensional interaction PES at the CCSD(T)-F12A/aug-cc-pVTZ level and the analysis of its angular expansion. In Section 3, state-to-state rotationally inelastic cross sections are calculated using the quantum close-coupling method, from which rate coefficients are obtained over the temperature range of 3–60 K. Section 4 examines the critical densities of rotational transitions and presents non-LTE radiative transfer calculations using RADEX for the four transitions observed toward TMC-1. The main conclusions are summarized in Section 5.

\section{The \textit{Ab Initio} Computed Interaction Potential}
\label{sec:PES}
\subsection{Potential energy surface}
The collision complex is described by ground-state $\mathrm{HC_2NCH^+}$ ($\mathrm{X^1\Sigma^+}$) interacting with a $\mathrm{He(^1S)}$ atom. We freeze the intramolecular coordinates of the ion and characterize the atom-rotor geometry by the Jacobi variables $R$ and $\theta$. This rigid-rotor treatment isolates rotational motion from the internal vibrational degrees of freedom; vibrational excitation and vibration-rotation coupling are not included explicitly. This approximation is also widely applied to related systems, for example HNSi/HSiN--He \citep{Tian2026-1} and CaO/CaS--He \citep{Tian2026} .

\begin{figure}
	\centering
	\includegraphics[width=\hsize]{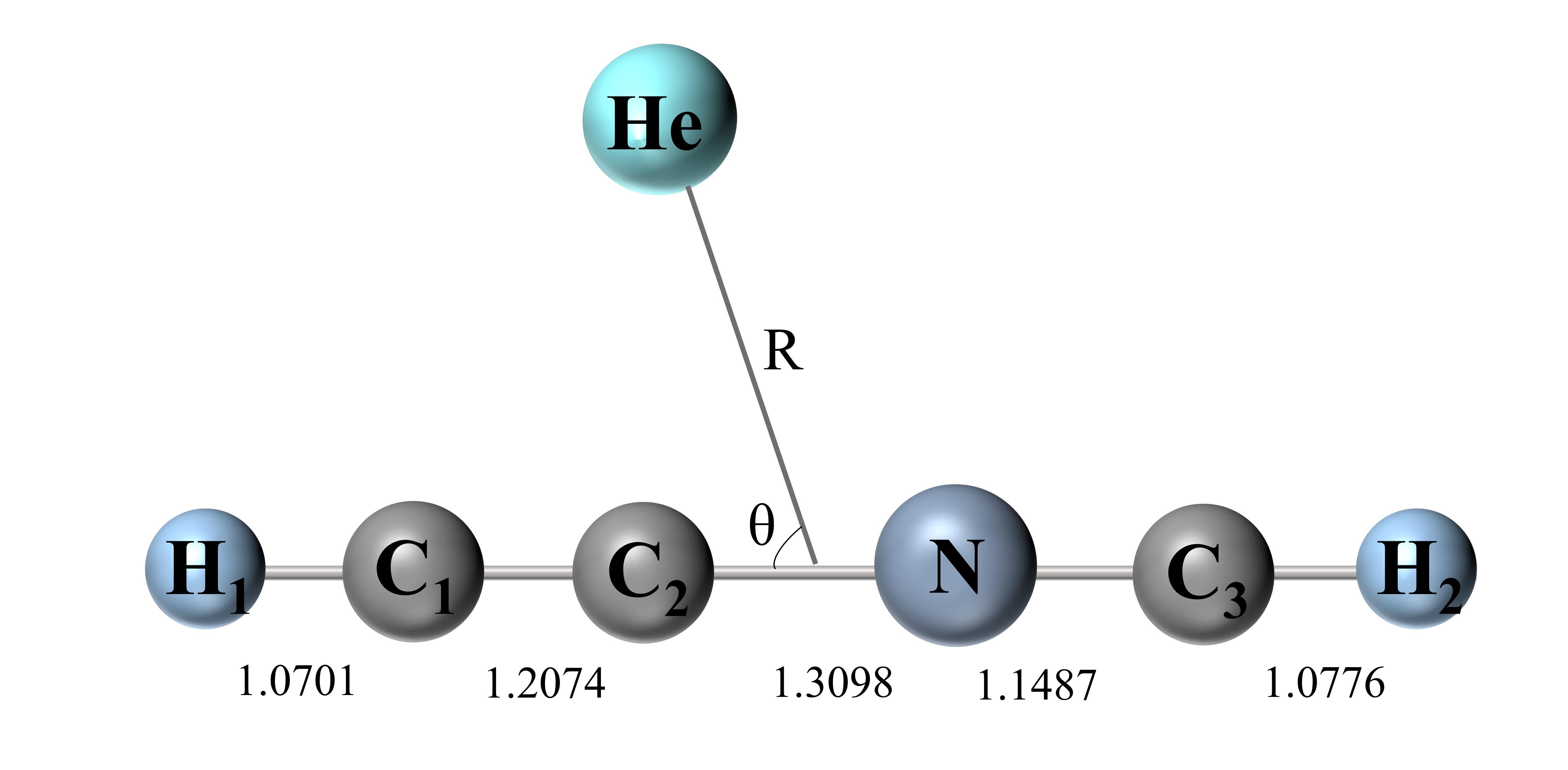}
	\caption{Jacobi coordinate system for the $\mathrm{HC_2NCH^+}$--He.}
	\label{fig.1}
\end{figure}

As defined in Figure~1, $R$ connects the molecular centre of mass to He, with $\theta = 0^\circ$ corresponding to $\mathrm{He-H_1-C_1-C_2-N-C_3-H_2}$ and $\theta = 180^\circ$ to approach from the opposite end. The equilibrium distances obtained at the CCSD(T)-F12A/aug-cc-pVTZ level are 1.0701, 1.2074, 1.3098, 1.1487, and 1.0776~\AA\ for $\mathrm{H_1-C_1}$, $\mathrm{C_1-C_2}$, $\mathrm{C_2-N}$, $\mathrm{N-C_3}$, and $\mathrm{C_3-H_2}$, respectively. The Mulliken population analysis yields atomic charges of $+0.40477$, $-1.19902$, $+0.82412$, $+0.55414$, $-0.38119$, and $+0.79719$~$e$ for $\mathrm{H_1}$, $\mathrm{C_1}$, $\mathrm{C_2}$, $\mathrm{N}$, $\mathrm{C_3}$, and $\mathrm{H_2}$, respectively, indicating a non-uniform charge distribution within $\mathrm{HC_2NCH^+}$.

A variable radial grid extending from 1.8 to 40.0~\AA, with a minimum spacing of 0.1~\AA, was combined with angular sampling at $5^\circ$ intervals between $0^\circ$ and $180^\circ$. The calculation records list 3626 geometries (the complete radial grid should be checked against the 37 angular samples). Electronic energies were obtained using explicitly correlated CCSD(T)-F12A with the aug-cc-pVTZ basis set \citep{Knizia2009}. To reduce basis-set superposition error, the interaction energy was evaluated with the counterpoise correction of \citet{Boys1970}:

\begin{equation}
	V(R,\theta) = E_{\mathrm{HCCNCH^+-He}}(R,\theta) - E_{\mathrm{HCCNCH^+}}(R,\theta) - E_{\mathrm{He}}(R,\theta),
\end{equation}

where $E_{\mathrm{HCCNCH^+-He}}$, $E_{\mathrm{HCCNCH^+}}$, and $E_{\mathrm{He}}$ are, respectively, the energies of the $\mathrm{HCCNCH^+-He}$ system, the $\mathrm{HCCNCH^+}$ molecule, and the He atom, calculated in the $\mathrm{HCCNCH^+-He}$ basis set.

As shown in Figure~2, the structure exhibits a clear orientational dependence. The deepest region of attraction is located near the $\theta = 180^\circ$ end of the molecule. Based on cubic spline interpolation, the minimum value---as reported in the computational results---occurs at $R \approx 5.01$~\AA\ and $\theta = 180^\circ$, with an interaction energy of approximately $-147.07~\mathrm{cm}^{-1}$. A second, significant region of attraction appears near a T-shaped geometry---specifically at $R \approx 3$~\AA\ and $\theta = 100^\circ$---where the contour value is approximately $110~\mathrm{cm}^{-1}$. The attraction toward the $\theta = 0^\circ$ end is weaker. The pronounced orientational dependence reflects the anisotropic interaction between HCCNCH$^+$ and He. At large intermolecular separations, the attraction is dominated by the charge-induced dipole interaction, whereas the short-range potential is also influenced by the non-uniform charge distribution, exchange repulsion, and dispersion interactions.

\begin{figure}
	\centering
	\includegraphics[width=\hsize]{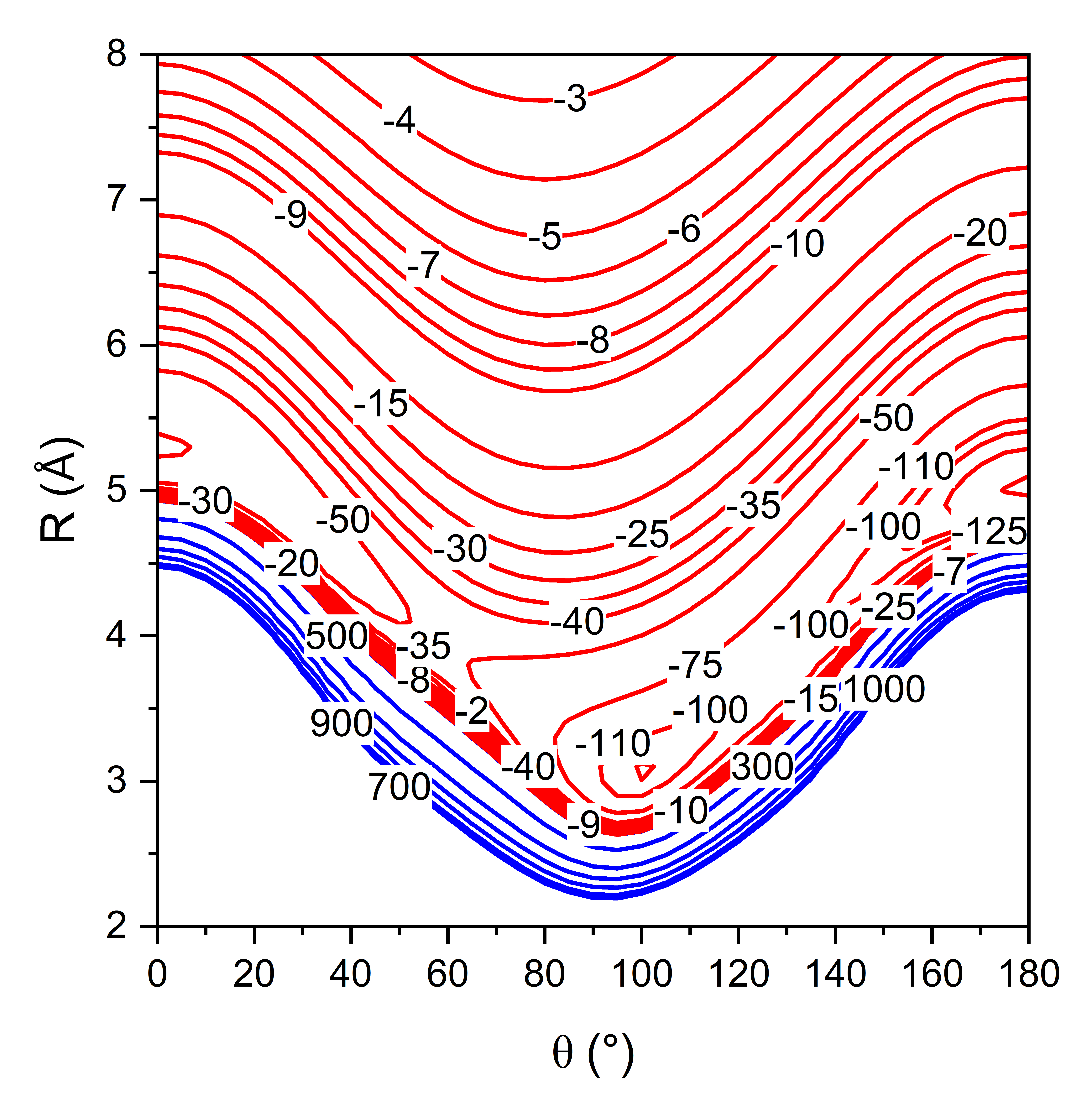}
	\caption{Contour plot  of the HCCNCH$^+$--He PES as a function of Jacobi coordinates $R$ and $\theta$. The potential energy is given in cm$^{-1}$, which negative and positive values are shown in red and blue, respectively.}
	\label{fig.2}
\end{figure}

To evaluate the accuracy of the CCSD(T)-F12A/aVTZ method for the $\mathrm{HCCNCH^+-He}$ system, we calculated one-dimensional potential energy curves for $\mathrm{HCCNCH^+-He}$ at angles of $\theta = 0^\circ$, $90^\circ$, and $180^\circ$. These calculations were performed using the CCSD(T)/aVXZ ($\mathrm{X = T, Q}$) method, with energies extrapolated to the complete basis set (CBS) limit \citep{Peterson1994}: 

\begin{equation}
	\label{eq.2}
	E_{\mathrm{CBS}} = \frac{E_X X^3 - E_Y Y^3}{X^3 - Y^3}.
\end{equation}

Here, $E_X$ and $E_Y$ denote the energies calculated with basis sets of cardinal numbers $X=4$ (AVQZ) and $Y=3$ (AVTZ), respectively.

\begin{figure}
	\centering
	\includegraphics[width=\hsize]{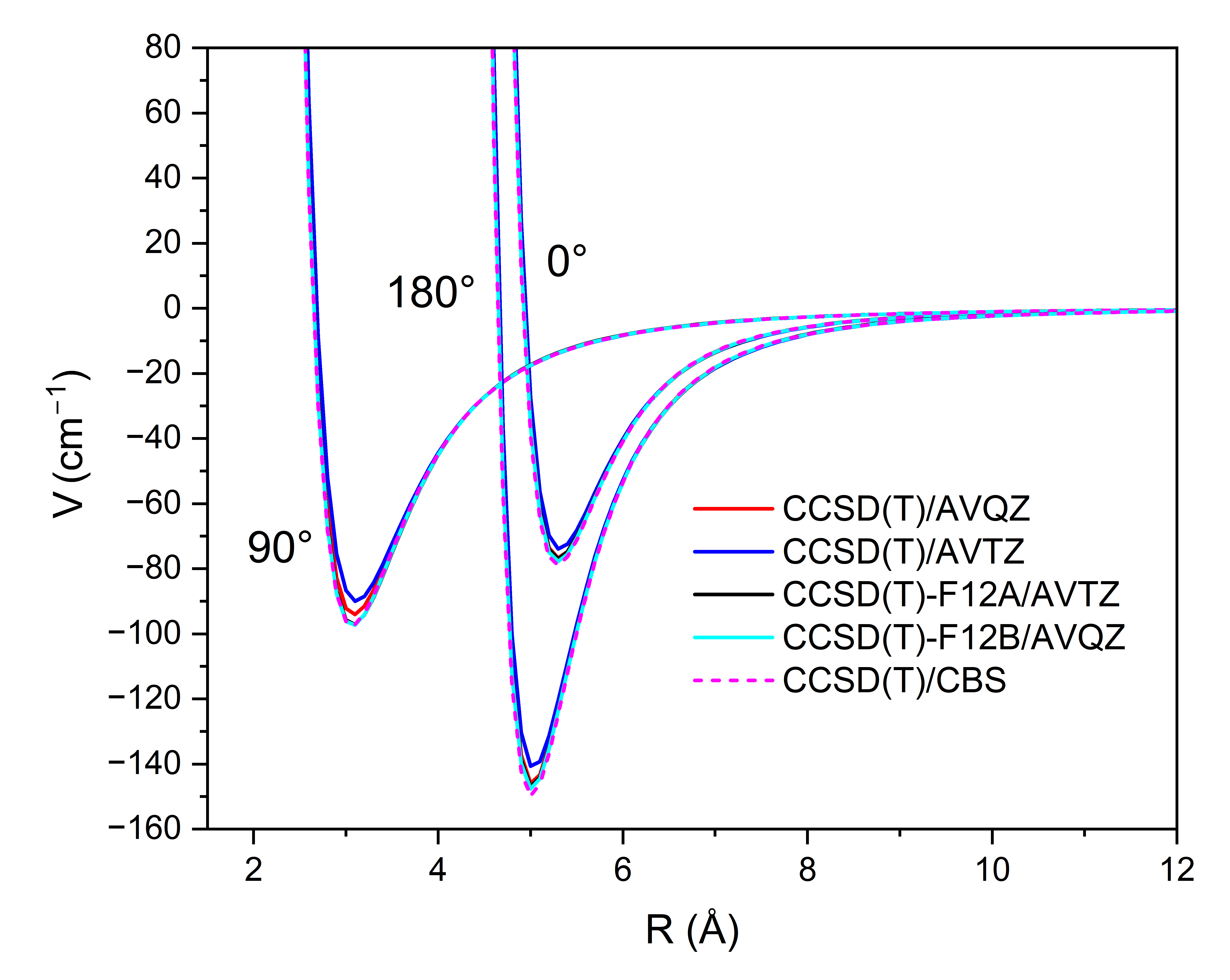}
	\caption{ One-dimensional PES of HCCNCH$^+$–He for $\theta = 0^\circ$, $90^\circ$ and $180^\circ$. These curves were calculated using the CCSD(T)-F12A/AVTZ method, as well as the CCSD(T)/aug-cc-pVXZ (X = T, Q) methods and extrapolated to the CBS limit.}
	\label{fig.3}
\end{figure}

As shown in Figure~3, the results obtained using CCSD(T)-F12A/aVTZ are in excellent agreement with those from CCSD(T)/aVQZ, providing a practical compromise between computational accuracy and efficiency. This method has also demonstrated considerable accuracy and efficiency in other van der Waals systems (e.g., $\mathrm{C_5}$--He \citep{Chefai2021}), which confirms the reliability of the theoretical approach employed in this study. All \textit{ab initio} calculations in this paper were performed using the MOLPRO software \citep{Werner2012}.

\subsection{Analytical Representation}
It should be noted that for elongated linear species such as $\mathrm{HCCNCH^+}$, the PES contains numerous high-energy ``ghost points'' at short intermolecular separations. In particular, when the center-of-mass distance is small and the collision path lies close to the molecular axis, the He atom can penetrate into the spatial region occupied by the carbon--nitrogen chain, producing an extremely large repulsive energy. Directly incorporating such points into a Legendre polynomial fit would allow the high-energy values to dominate the fitting procedure, degrading the accuracy in the low-energy region that is essential for scattering calculations and possibly inducing numerical instability. Following strategies adopted for other long-chain collision systems \citep{Gonzalez2024, Sahnoun2018, Khadri2020}, a smooth transition between the low- and high-energy regimes can be introduced by applying suitable energy thresholds. This treatment suppresses the impact of the high-energy region on scattering calculations while retaining the reliability of the crucial low-energy part. The procedure is described below:

\begin{equation}
	\label{eq.3}
	V_s =
	\begin{cases}
		V_a, & V_a \le V_{T1}, \\[4pt]
		V_{T1} + (V_{T2}-V_{T1})\,S\!\left(\dfrac{V_a-V_{T1}}{V_{T2}-V_{T1}}\right),
		& V_{T1} < V_a \le V_{T2}, \\[8pt]
		V_{T1} + \dfrac{2}{\pi}(V_{T2}-V_{T1}), & V_a > V_{T2}.
	\end{cases}
\end{equation}

Here, $V_s$ and $V_a$ denote the scaled potential energy and the original \textit{ab initio} energy, respectively. $V_{T1}$ and $V_{T2}$ are two energy thresholds, set to 2000 and 20000 cm$^{-1}$ in the present work. The switching between the three scaling regions is governed by a function $S(x) = \frac{2}{\pi} \sin \left[ \frac{\pi}{2} \sin \left( \frac{\pi}{2} x \right) \right]$ . which ensures a proper and smooth transition between the different regions \citep{Gonzalez2024}.

To characterize the HCCNCH$^+$–He interaction potential, we adopted the standard Legendre expansion form reported by \citet{Werner1988} and performed fitting processing on the original two-dimensional mesh data obtained from ab initio calculations:

\begin{equation}
	\label{eq.4}
	\ V(R,\theta )=\sum\limits_{\lambda =0}^{{{\lambda }_{\max }}}{{{V}_{\lambda }}}(R){{P}_{\lambda }}(\cos \theta ) \,
\end{equation}
where $P_{\lambda}(\cos\theta)$ is the Legendre polynomial of order $\lambda$, and $V_{\lambda}(R)$ is the corresponding radial coefficient. Using the orthogonality of the Legendre functions, the coefficients are obtained from:

\begin{equation}
	V_{\lambda}(R) = \frac{2\lambda + 1}{2} \int_{0}^{\pi} V(R,\theta) P_{\lambda}(\cos\theta) \sin\theta \, d\theta,
\end{equation}

The expansion is truncated at $\lambda_{\max} = 56$, and the reported relative deviation between the analytical expression and the original mesh is approximately $0.1\%$. Figure~4 shows the low-order coefficients for $\lambda = 0$--$5$. Among the anisotropy terms shown, the absolute amplitude of the $V_2$ curve is relatively large, indicating that the second-order angular component makes a significant contribution to the interaction. The $V_2$ term can directly couple to channels that comply with the angular momentum selection rule, including the cases of $\Delta j = 0$ and $\pm 2$ \citep{McCurdy1977}; therefore, it may have a significant effect on $\Delta j = 2$ scattering. However, the actual transition probability also depends on the remaining $V_\lambda$ terms, the rotational energy spacing, and the channel coupling matrix elements.

\begin{figure}
	\centering
	\includegraphics[width=\hsize]{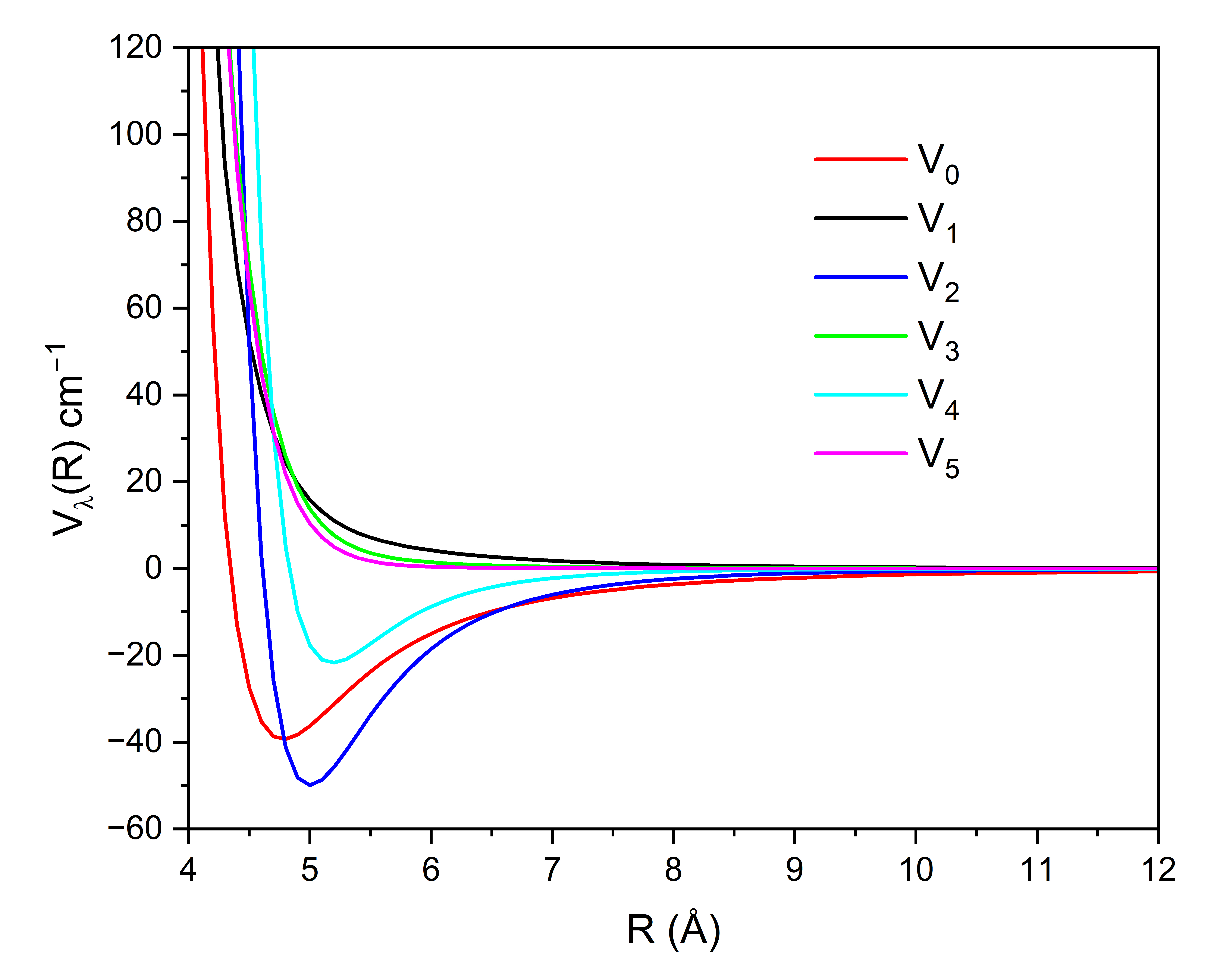}
	\caption{Radial coefficients $V_\lambda$ (in cm$^{-1}$) for $\lambda=0$--5 versus the distance $R$ for the HCCNCH$^+$--He system.}
	\label{fig.4}
\end{figure}

A reliable analytical representation of $V_{\lambda}(R)$ across the full intermolecular distance range is a prerequisite for quantum scattering calculations. Particular care must be taken to ensure an accurate fit in the long-range region, since it governs the asymptotic boundary conditions required to obtain reliable scattering results.

\begin{equation}
	\begin{split}
		U_{\mathrm{ind}}(R,\theta) ={}& -\frac{1}{2}\frac{\alpha}{(4\pi\varepsilon_0)^2}\left(\frac{e^2}{R^4}+\frac{2\mu^2}{R^6}\right) - \frac{2e\mu\alpha}{R^5(4\pi\varepsilon_0)^2}\cos(\theta) \\
		&- \frac{\alpha\mu^2}{2R^6(4\pi\varepsilon_0)^2}\left(3\cos^2(\theta)-1\right) + \cdots,
	\end{split}
\end{equation}

At $\theta = 90^\circ$, its leading term can be written in atomic units as

\begin{equation}
	U_{\mathrm{ind}}(R,\theta = 90^\circ) = -\frac{\alpha}{2R^4},
\end{equation}

where $\alpha_{\mathrm{He}}$ is the static polarizability of helium. Figure~5 compares the long-range ab initio potential with the analytical induction form. Beyond approximately $R = 18$~\AA, the two curves approach one another, indicating that the fitted potential reproduces the expected $R^{-4}$ asymptotic behaviour and provides a suitable long-range description for the low-temperature scattering calculations.

\begin{figure}
	\centering
	\includegraphics[width=\hsize]{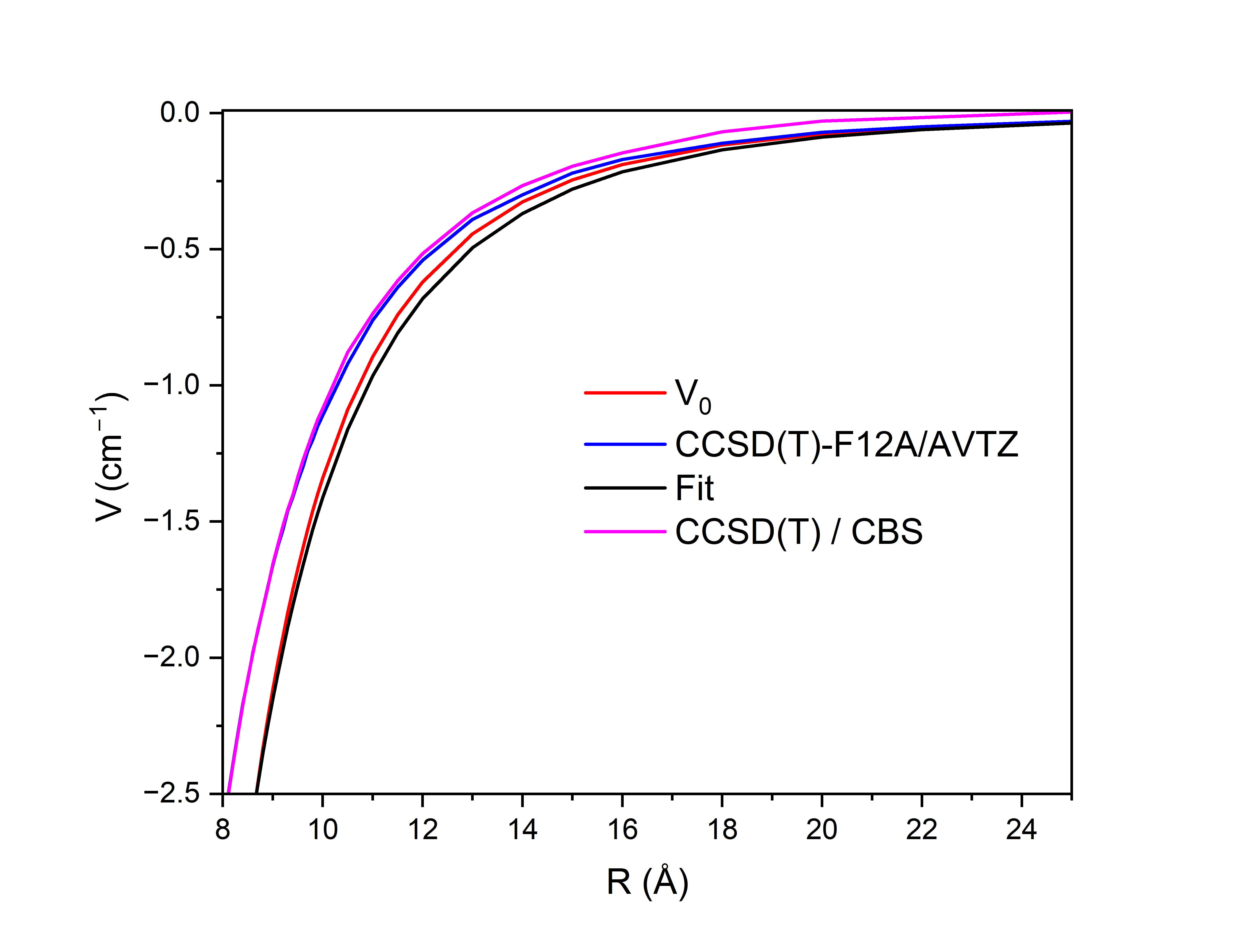}
	\caption{Comparison between the long-range ab initio and analytical potential energies of the $\mathrm{HCCNCH^+}$--He system for $\theta = 90^\circ$.}
	\label{fig.5}
\end{figure}

\section{Scattering calculations and collisional properties}
\label{Scat cal}
\subsection{Cross sections}
After the PES fitting, the close-coupling (CC) method was used to calculate the collision cross sections $\sigma_{j\rightarrow j'}(E_{\mathrm{c}})$ for collision energies up to $500~\mathrm{cm}^{-1}$. The state-to-state integral cross section for a transition from the initial rotational level $j$ to the final level $j'$ is given by \citep{Green1975}:

\begin{equation}
	\label{eq.5}
	\begin{split}
		\sigma_{j \to j'}(E_k) ={}& \frac{\pi}{k_j^2 (2j+1)} \sum_{J=0} \sum_{l=|J-j|}^{J+j} \sum_{l'=|J-j'|}^{J+j'} (2J+1) \\
		&\times \left| \delta_{jj'} \delta_{ll'} - S_{jj'll'}^{J}(E) \right|^2 .
	\end{split}
\end{equation}

In the equation above, $k_j = \sqrt{2\mu(E - E_j)} / \hbar$ stands for the wave vector in the incident channel, $E$ is the total energy of the system, and ($E_j$) corresponds to the rotational energy of the initial state. The following equation gives the rotational energy level of HCCNCH$^+$.

\begin{equation}
	\label{eq.6}
	\ E_j = B_0\,j(j+1) - D_0\,[j(j+1)]^2 \, .
\end{equation}

For the $\mathrm{HCCNCH^+}$--He collision system, the reduced mass is $\mu = 3.71662307~\mathrm{amu}$. We adopt the rotational constant $B_0 = 0.155589~\mathrm{cm}^{-1}$ and centrifugal distortion constant $D_0 = 1.73 \times 10^{-8}~\mathrm{cm}^{-1}$ taken from \citet{agundez2022}. The orbital angular momenta before and after the collision are represented by $l$ and $l'$, respectively, while $J$ denotes the total angular momentum.

The collisional data set includes all rotational de-excitation transitions among the rotational levels
$0\leq j\leq16$. For the discussion of the scattering properties, we focus on selected transitions with
$|\Delta j|=1$, 2, and 3. The collision-energy grid uses steps of $0.1~\mathrm{cm}^{-1}$ from $0.1$ to $50~\mathrm{cm}^{-1}$, $0.5~\mathrm{cm}^{-1}$ from $50$ to $100~\mathrm{cm}^{-1}$, $1~\mathrm{cm}^{-1}$ from $100$ to $300~\mathrm{cm}^{-1}$, and $5~\mathrm{cm}^{-1}$ from $300$ to $500~\mathrm{cm}^{-1}$. The rotational basis cutoff is varied with collision energy: $j_{\mathrm{MAX}} = 25$ for $E \le 300~\mathrm{cm}^{-1}$ and $j_{\mathrm{MAX}} = 27$ for $300 < E \le 500~\mathrm{cm}^{-1}$. The convergence tests report cross-section variations below approximately $5\%$ over the tested energy range.

The radial propagation range is $R_{\mathrm{MIN}} = 2.0$~\AA\ to $R_{\mathrm{MAX}} = 30.0$~\AA. Thirty integration steps per de Broglie wavelength are used for $E < 50~\mathrm{cm}^{-1}$, and 10 steps are used at higher energies. The total angular momentum $J_{\mathrm{tot}}$ (JTOTU in MOLSCAT) is automatically converged at each collision energy, with a maximum allowed value of 99999. The diagonal and off-diagonal convergence tolerances are DTOL $= 0.1$~\AA$^2$ and OTOL $= 0.005$~\AA$^2$, respectively. The short-range coupled equations are propagated using the modified log-derivative method of Manolopoulos \citep{Manolopoulos1986}, while the Airy propagator is used at long range \citep{Alexander1987}. All scattering calculations are performed with MOLSCAT \citep{Hutson2019}.

\begin{figure*}
	\centering
	\includegraphics[width=\hsize]{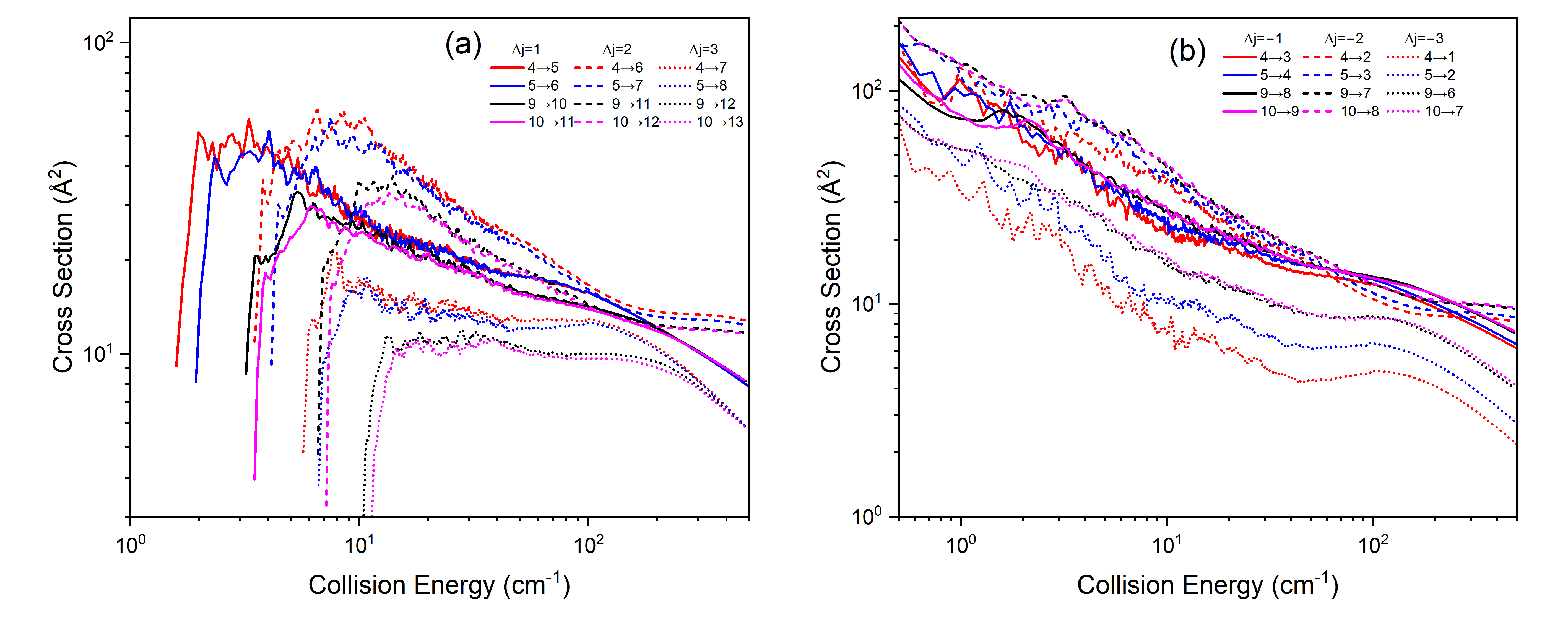}
	\caption{Inelastic state-to-state cross-sections (in units of \AA$^2$) as a function of collision energy for rotational (a) excitation and (b) de-excitation of HCCNCH$^+$ with He.}
	\label{fig.6}
\end{figure*}

Figure~6 presents the rotational excitation cross sections for four representative transitions ($4\rightarrow3$, $5\rightarrow4$, $9\rightarrow8$, and $10\rightarrow9$) in the $\mathrm{HCCNCH^+}$--He system. In panel (a), similar to typical molecule--He collision systems, a highly dense resonance structure is observed at energies below approximately $100~\mathrm{cm}^{-1}$; these resonances are associated with quasi-bound states arising from the interaction potential, specifically shape resonances and Feshbach resonances. As the collision energy increases, these resonance features gradually diminish, and the cross sections evolve into a smoother, generally declining distribution. At higher energies, the $\Delta j = +2$ channels typically make a significant contribution, as do the $\Delta j = +1$ channels, whereas the overall contribution from the $\Delta j = +3$ channels remains relatively weak.

The de-excitation cross sections shown in Figure~6(b) also exhibit prominent low-energy resonances. At lower collision energies, for a given initial state, the $\Delta j = -2$ channels are almost entirely dominant. As the energy rises, the curves for $\Delta j = -1$ and $\Delta j = -2$ gradually converge and even intersect in certain energy ranges, though the $\Delta j = -2$ channels soon regain dominance; the $\Delta j = -3$ channels remain generally weak. This preference for even-valued $\Delta j$ transitions stems from the dominance of the $\lambda = 2$ anisotropy term in the interaction PES ---a finding that aligns well with the previously discussed transition trends for this molecular system.

\subsection{Rate coefficients}

The state-to-state rate coefficients are obtained by averaging the integral cross sections over a Maxwell--Boltzmann distribution of collision energies. For de-excitation from an initial level $j$ to a lower level $j'$, the thermal rate coefficient is:

\begin{equation}
	\label{eq.7}
	{{k}_{j\to {j}'}}(T)={{\left( \frac{8}{\pi \mu k_{\text{B}}^{3}{{T}^{3}}} \right)}^{1/2}}\int_{0}^{\infty }{{{E}_{k}}}{{\sigma }_{j\to {j}'}}({{E}_{k}}){{e}^{-{{E}_{k}}/{{k}_{\text{B}}}T}}d{{E}_{k}}.
\end{equation}

where μ is the reduced mass of the HCCNCH+–He collision system, and kB is the Boltzmann constant. The reverse excitation rates are obtained from detailed balance:

\begin{equation}
	k_{j'\rightarrow j}(T) = \frac{2j+1}{2j'+1} \exp\left[-\frac{E_j - E_{j'}}{k_{\mathrm{B}}T}\right] k_{j\rightarrow j'}(T), \quad j > j'.
\end{equation}

\begin{figure*}
	\centering
	\includegraphics[width=\hsize]{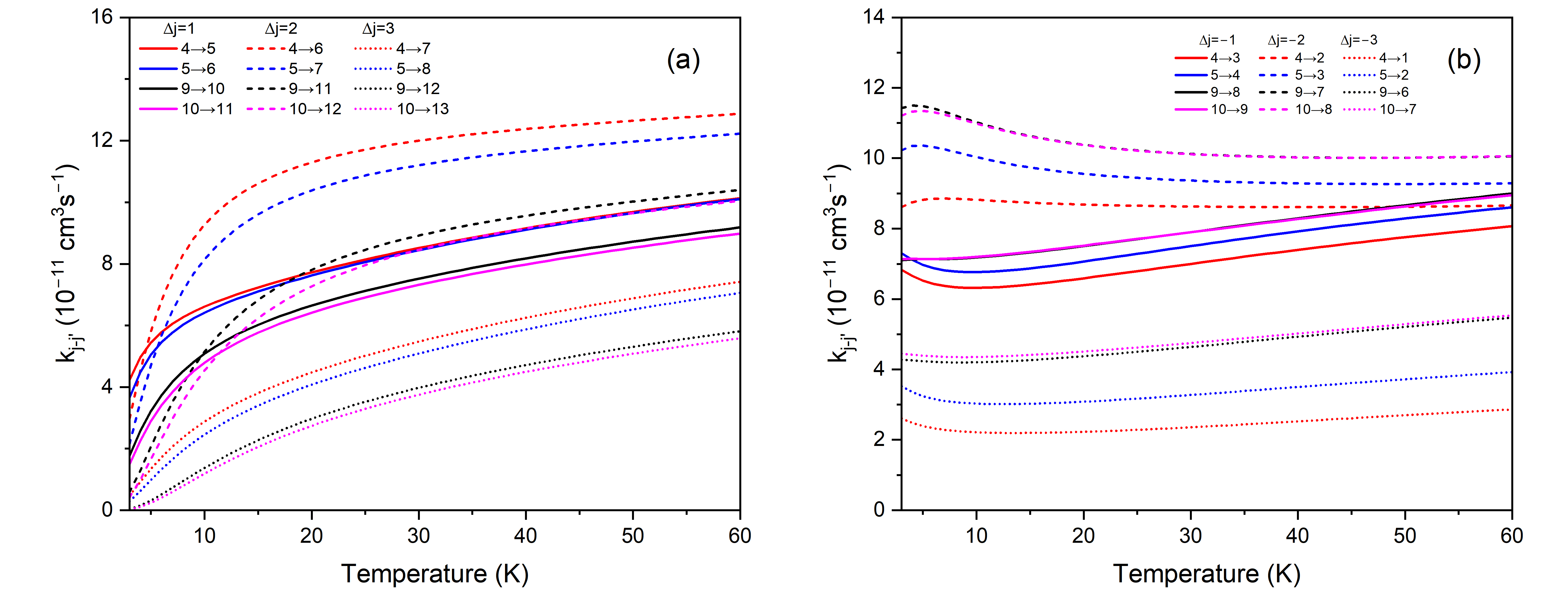}
	\caption{State-to-state rate coefficients as a function of temperature for rotational (a) excitation and (b) de-excitation of HCCNCH$^+$ with He.}
	\label{fig.7}
\end{figure*}

The calculated rate coefficients cover a temperature range of 3--60 K. Figure~7(a) illustrates the temperature dependence of the excitation rate coefficients for three transition channels: $\Delta j = +1$, $+2$, and $+3$. As shown in Figure~7(a), excitation rates generally increase with temperature, with the most rapid growth occurring at the lower end of the temperature range. For a given initial energy level, the $\Delta j = +1$ transition rates are typically higher at the lowest temperatures, whereas the $\Delta j = +2$ transition rates exhibit a faster rate of increase. The curves for the $4\rightarrow6$ and $5\rightarrow7$ transitions overtake those for the $4\rightarrow5$ and $5\rightarrow6$ transitions at relatively lower temperatures, while the corresponding crossovers for the $9\rightarrow11$ and $10\rightarrow12$ transitions occur at higher temperatures. Rates for the $\Delta j = +3$ channels also increase with temperature but remain significantly lower than those for the other two groups of channels. For a fixed $\Delta j$, excitation rates are generally higher when the initial rotational energy level is lower, decreasing as the initial $j$ value increases---a trend consistent with the combined effects of rotational energy gaps and channel dynamics. At low temperatures, the larger energy gap associated with $\Delta j = +2$ transitions leads to stronger Boltzmann suppression compared to the $\Delta j = +1$ channel. As the temperature rises, this suppression diminishes, allowing the propensity associated with the stronger $V_2$ anisotropy to manifest. Furthermore, the spacing between rotational energy levels increases with the value of $j$, which also contributes to this transition occurring at higher temperatures.

De-excitation rate coefficients exhibit a different pattern (Figure~7(b)). For each initial state shown, the rate coefficients for $\Delta j = -2$ transitions are consistently higher than those for $\Delta j = -1$ and $\Delta j = -3$ transitions across the entire temperature range plotted. At low temperatures, the rates for the $9\rightarrow7$ and $10\rightarrow8$ transitions show a gradual decline toward 60 K, while the $4\rightarrow2$ and $5\rightarrow3$ transitions also display relatively weak temperature dependence. In contrast, the $\Delta j = -1$ rates for the $4\rightarrow3$ and $5\rightarrow4$ transitions reach a shallow minimum near 10 K before beginning to rise; the rates for the $9\rightarrow8$ and $10\rightarrow9$ transitions similarly increase at moderate to high temperatures. The rates for the less prominent $\Delta j = -3$ channels typically show an initial slight decline, followed by a gradual rise. Therefore, for the selected transitions, the preference for $\Delta j = -2$ remains significant; although the rate coefficient for $\Delta j = -1$ de-excitation increases with rising temperature---thereby narrowing the gap between the two---the relatively large $V_2$ term provides a plausible explanation for these findings. Unlike excitation processes, for a given $\Delta j$ transition, the de-excitation rate coefficient tends to be lower when the initial rotational energy level is lower.

\section{Astrophysical applications}

$\mathrm{H_2}$ is the most important collision partner in interstellar molecular clouds, and accurate astrophysical modeling requires the collision rate coefficients of the $\mathrm{HCCNCH^+-H_2}$ system. However, current research lacks relevant data for $\mathrm{HCCNCH^+-H_2}$. We used the polarizability and reduced-mass scaling approximation method to estimate the $\mathrm{HCCNCH^+-H_2}$ coefficients by scaling the calculated $\mathrm{HCCNCH^+-He}$ collision rate coefficients (resulting in a scaling factor of 2.71)\citep{gonzalez2020}:

\begin{equation}
	k_{\mathrm{H_2}} = \sqrt{\frac{\alpha^{\mathrm{st}}(\mathrm{H_2}) / \mu_{\mathrm{HCCNCH^+-H_2}}}{\alpha^{\mathrm{st}}(\mathrm{He}) / \mu_{\mathrm{HCCNCH^+-He}}}} \, k_{\mathrm{He}},
\end{equation}

where $\alpha^{\mathrm{st}}(\mathrm{He}) = 1.384~a_0^3$ and $\alpha^{\mathrm{st}}(\mathrm{H_2}) = 5.314~a_0^3$ are the static polarizabilities of He and $\mathrm{H_2}$, respectively. The reduced mass approximation is used only to correct for differences in the inertia of the colliding systems. It does not account for the difference in interaction potential between $\mathrm{HCCNCH^+-He}$ and $\mathrm{HCCNCH^+-H_2}$, nor does it explicitly incorporate the rotational structure of $\mathrm{H_2}$. Previous studies have shown that the reaction rates of $\mathrm{H_2}$ and He can vary significantly depending on the molecular species and transition type \citep{Lique2006, Denis2013}. Therefore, the scaled $\mathrm{H_2}$ rate used here is only for exploratory radiative transfer analysis and should not be interpreted as dedicated $\mathrm{HCCNCH^+-H_2}$ scattering data.

In real astrophysical environments, whether the molecular energy level population follows a LTE distribution depends on the relative rates of collision and radiation processes. Since the critical density $n_{\mathrm{c}}$ is a key factor in determining whether the energy level population is dominated by collisional or radiative effects, we first calculated it, expressed as follows \citep{tielens2005}:

\begin{equation}
	n_{\mathrm{c}} = \frac{A_{ij}}{\sum_{j<i} k_{ij}},
\end{equation}

where $A_{ij}$ is the Einstein coefficient for spontaneous emission, and the denominator is the sum of the de-excitation rates from the upper energy level to all lower rotational states.

This physical quantity is frequently used to assess whether molecular emission in interstellar environments is in a state of LTE \citep{Lique2014}. Inspired by the detection of $\mathrm{HCCNCH^+}$ in TMC-1 \citep{agundez2022}, we focus on the four rotational transitions ($4\rightarrow3$, $5\rightarrow4$, $9\rightarrow8$, and $10\rightarrow9$) covered by those observations. We have calculated the Einstein $A$ coefficients for $\Delta j = -1$ transitions involving upper energy levels up to $j = 10$; these values are provided as online supplementary data (see the ``Data Availability'' section for details). The critical densities for the first ten
rotational transitions at kinetic temperatures ($T_{\mathrm{kin}}$) of 5 K, 10 K, and 20 K are summarized in Table~1. The critical densities listed in Table 1 are derived from the original He collisional rate coefficients, whereas the subsequent RADEX calculations employ the scaled H$_2$ rate coefficients. Consequently, the corresponding H$_2$ critical densities are lower by a factor of 2.71.

\label{sec:astro}
\begin{table}
	\caption{Critical densities $n_{\mathrm{c}}$ ($\mathrm{cm}^{-3}$) of HCCNCH$^+$ at 5, 10, and 20\,K for the observed transitions,calculated using the HCCNCH$^+$–He collisional rate coefficients.}
	\label{tab:1}
	\centering
	\small
	\setlength{\tabcolsep}{6pt}
	\begin{tabular}{lccc}
		\hline\hline
		$j\rightarrow j'$ & 5\,K & 10\,K & 20\,K \\
		\hline
		$1\rightarrow0$ & $1.3448\times10^{3}$ & $1.5253\times10^{3}$ & $1.4571\times10^{3}$ \\
		$2\rightarrow1$ & $3.8752\times10^{3}$ & $4.1080\times10^{3}$ & $4.0505\times10^{3}$ \\
		$3\rightarrow2$ & $9.1791\times10^{3}$ & $9.4005\times10^{3}$ & $9.2208\times10^{3}$ \\
		$4\rightarrow3$ & $1.7039\times10^{4}$ & $1.7367\times10^{4}$ & $1.7154\times10^{4}$ \\
		$5\rightarrow4$ & $2.7143\times10^{4}$ & $2.8061\times10^{4}$ & $2.8105\times10^{4}$ \\
		$6\rightarrow5$ & $4.1549\times10^{4}$ & $4.2817\times10^{4}$ & $4.2894\times10^{4}$ \\
		$7\rightarrow6$ & $6.0608\times10^{4}$ & $6.2177\times10^{4}$ & $6.2178\times10^{4}$ \\
		$8\rightarrow7$ & $8.3828\times10^{4}$ & $8.6155\times10^{4}$ & $8.6378\times10^{4}$ \\
		$9\rightarrow8$ & $1.1394\times10^{5}$ & $1.1622\times10^{5}$ & $1.1627\times10^{5}$ \\
		$10\rightarrow9$ & $1.4881\times10^{5}$ & $1.5186\times10^{5}$ & $1.5203\times10^{5}$ \\
		\hline
	\end{tabular}
\end{table}

\begin{figure*}
	\centering
	\includegraphics[width=\hsize]{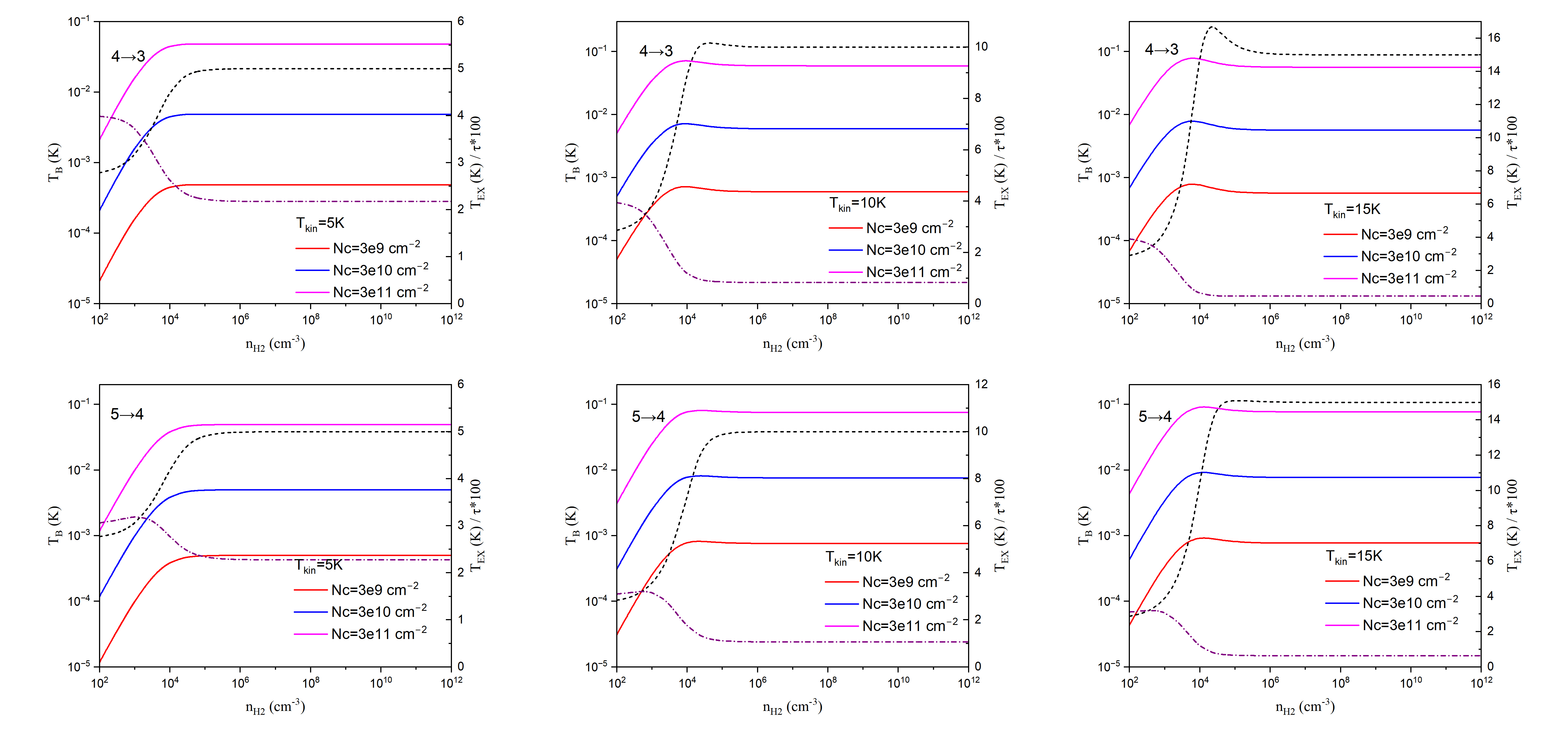}
	\caption{For three different HCCNCH$^+$ column densities, the excitation temperatures (black dashed lines) and brightness temperatures (coloured curves) corresponding to the $4\rightarrow3$ and $5\rightarrow4$ transitions of HCCNCH$^+$ are shown as a function of H$_2$ density. The assumed kinetic temperatures are 5 K, 10 K, and 15 K, respectively. The red, blue, and magenta solid curves represent the brightness temperatures for HCCNCH$^+$ column densities of $3.0 \times 10^9$, $3.0 \times 10^{10}$, and $3.0 \times 10^{11}$ cm$^{−2}$, respectively. The black dashed curves represent the excitation temperatures, while the colored dash-dotted curves represent the corresponding optical depths multiplied by a factor of 100 for clarity. The horizontal axis represents the H$_2$ volume density.}
	\label{fig.8}
\end{figure*}

Radiative transfer calculations were performed using the RADEX code \citep{van2007}. The large velocity gradient (LVG) geometry was adopted for the escape probability calculations, with a background radiation temperature of 2.73 K and a line width of 0.6 km s$^{-1}$. The molecular data set includes rotational levels up to \(j=16\) and all state-to-state collisional de-excitation transitions among these levels. We focused on four transitions from the observational sample of \citet{agundez2022}: the $4\rightarrow3$, $5\rightarrow4$, $9\rightarrow8$, and $10\rightarrow9$ transitions. The corresponding results are presented in Figures 8 and 9. Figure 8 shows the excitation and brightness temperatures of the $4 \rightarrow 3$ and $5 \rightarrow 4$ transitions as functions of the H$_2$ density. At low densities, radiative processes dominate the rotational level populations, and the excitation temperatures remain relatively low. With increasing H$_2$ density, collisional excitation becomes progressively more efficient, leading to an increase in both $T_{\mathrm{ex}}$ and $T_{\mathrm{B}}$, here, \(T_B\) denotes the background-subtracted Rayleigh–Jeans equivalent radiation temperature (\(T_R\)) returned by RADEX \citep{van2007}. At intermediate densities, particularly at kinetic temperatures of 10 and 15 K, some low-$j$ transitions exhibit superthermal excitation, with $T_{\mathrm{ex}}>T_{\mathrm{kin}}$. The brightness temperatures of these transitions also exhibit weak maxima before approaching their high-density limits. At sufficiently high densities, collisions progressively establish a nearly thermal distribution of rotational populations, causing $T_{\mathrm{ex}}$ to approach $T_{\mathrm{kin}}$. The corresponding stabilization of the level populations and optical depth leads to a plateau in $T_{\mathrm{B}}$, while the lines remain optically thin. Increasing the column density enhances the brightness temperature approximately proportionally, consistent with the optically thin nature of the emission.

\begin{figure*}
	\centering
	\includegraphics[width=\hsize]{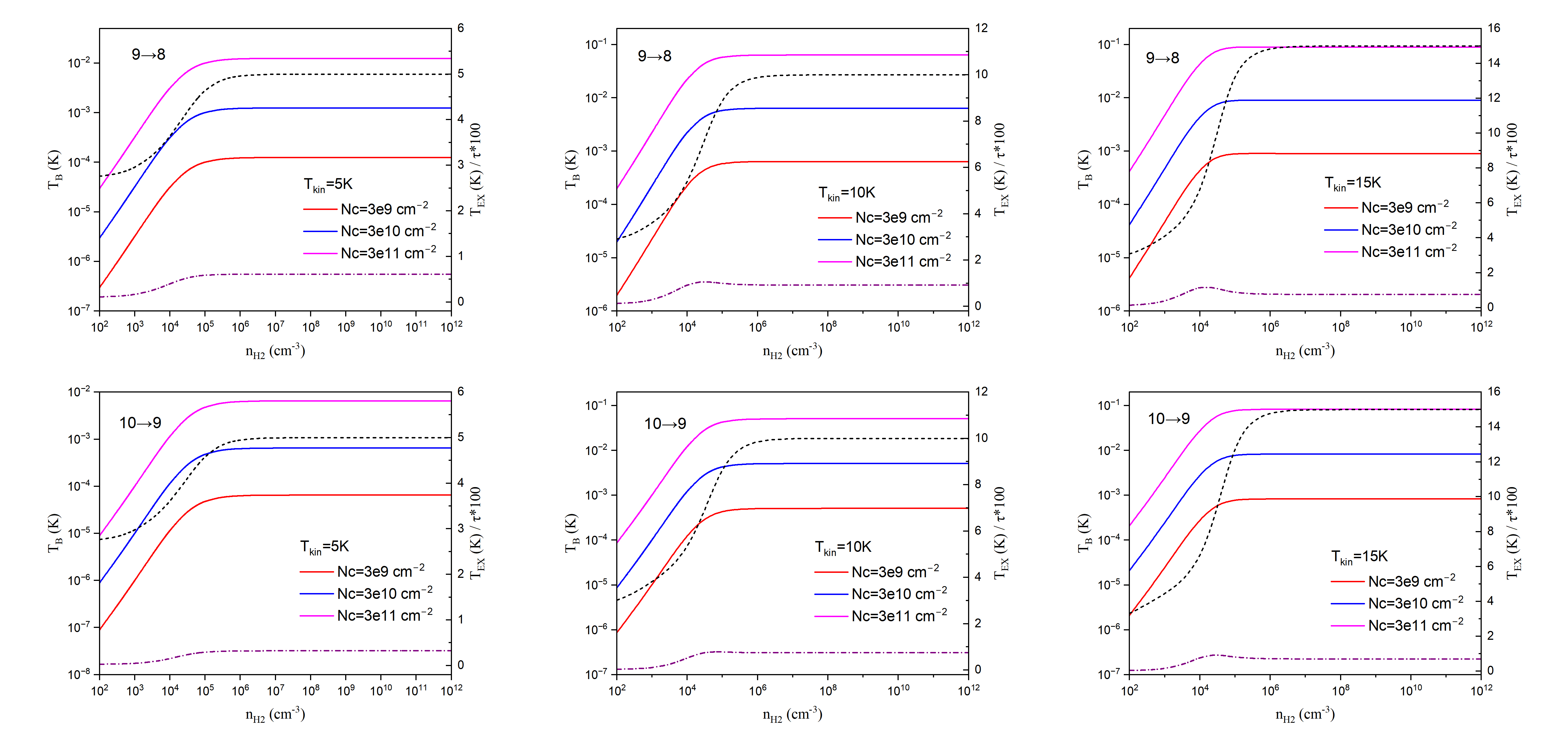}
	\caption{For three different HCCNCH$^+$ column densities, the excitation temperatures (black dashed lines) and brightness temperatures (coloured curves) corresponding to the $9\rightarrow8$ and $10\rightarrow9$ transitions of HCCNCH$^+$ are shown as a function of H$_2$ density. The assumed kinetic temperatures are 5 K, 10 K, and 15 K, respectively. The red, blue, and magenta solid curves represent the brightness temperatures for HCCNCH$^+$ column densities of $3.0 \times 10^9$, $3.0 \times 10^{10}$, and $3.0 \times 10^{11}$ cm$^{−2}$, respectively. The black dashed curves represent the excitation temperatures, while the colored dash-dotted curves represent the corresponding optical depths multiplied by a factor of 100 for clarity. The horizontal axis represents the H$_2$ volume density.}
	\label{fig.9}
\end{figure*}

Figure 9 presents the corresponding results for the higher-$j$ transitions, $9 \rightarrow 8$ and $10 \rightarrow 9$. Compared with the lower-$j$ transitions, their excitation temperatures increase more gradually toward the kinetic temperature, and thermalization generally requires higher H$_2$ densities. This behaviour can be attributed to their larger spontaneous radiative decay rates and higher critical densities, together with the reduced efficiency of collisional excitation across larger rotational energy gaps at low temperatures. At $T_{\mathrm{kin}}=5$ K, the brightness temperatures of the higher-$j$ transitions are considerably lower than those of the lower-$j$ transitions because of the smaller populations of the upper rotational levels. As the kinetic temperature increases, the populations of these higher rotational levels increase, resulting in stronger emission and reducing the difference in brightness temperature between the low- and high-$j$ transitions. As the kinetic temperature increases, the populations of the higher rotational levels increase, enhancing the emission from the higher-$j$ transitions. At $T_{\rm kin}=15$~K and sufficiently high H$_2$ densities, the brightness temperatures of the higher-$j$ transitions become comparable to those of the lower-$j$ transitions at the same column density. This behaviour reflects the redistribution of rotational populations towards higher energy levels with increasing kinetic temperature.

Although the critical densities in Table~1 are $1.7\times10^4$ and $2.8\times10^4~\mathrm{cm}^{-3}$ for $4\rightarrow3$ and $5\rightarrow4$, and $1.1\times10^5$ and $1.5\times10^5~\mathrm{cm}^{-3}$ for $9\rightarrow8$ and $10\rightarrow9$, the RADEX saturation plateaus appear at somewhat lower effective densities because multi-level coupling, optical depth, and background radiation modify the net thermalization. It is worth noting that the differences between Figures~8 and~9 are not merely numerical trends but reflect the competition between collisional pumping and radiative decay across different rotational levels of $\mathrm{HCCNCH^+}$. For the lower-$j$ transitions ($4\rightarrow3$ and $5\rightarrow4$), the smaller energy spacings and lower critical densities allow collisional pumping to become efficient at intermediate $\mathrm{H_2}$ densities while radiative decay remains relatively slow, driving the populations out of thermal equilibrium and producing superthermal excitation with $T_{\mathrm{ex}} > T_{\mathrm{kin}}$. TThis behavior is likely related to—and in part driven by—a significant $V_2$ ($\lambda = 2$) anisotropy in the PES, as well as an enhanced $\Delta j = +2$ excitation channel identified in scattering calculations; radiative transfer and optical depth effects also play a role. In contrast, transitions involving higher $j$ values ​​(such as $9\rightarrow8$ and $10\rightarrow9$) possess larger energy gaps and higher critical densities. Collisional excitation for these transitions must overcome a higher rotational threshold, and the detailed balance factor is smaller at low temperatures; consequently, these spectral lines only approach the kinetic temperature when the $\mathrm{H_2}$ density is sufficiently high. It should be noted that the $\mathrm{H_2}$ collisional rate coefficients used in the RADEX calculations presented here are approximations, derived by scaling He-collision rates based on polarizability and reduced mass. While these results provide a qualitative explanation for the excitation of the four spectral lines observed toward TMC-1, the quantitative excitation temperatures and critical densities require further validation through scattering calculations specifically tailored to the $\mathrm{HCCNCH^+}$–$\mathrm{H_2}$ system.

\section{Discussion and conclusions}
\label{sec:conclusions}
This study investigates rotationally inelastic collisions between $\mathrm{HCCNCH^+}$ and He. A two-dimensional PES was constructed using the CCSD(T)-F12A/AVTZ method; its global minimum is located at $R = 5.01$~\AA\ and $\theta = 180.0^\circ$, with a depth of $147.07~\mathrm{cm}^{-1}$. Using the close-coupling (CC) method, we calculated state-to-state inelastic integral cross sections and rate coefficients for rotational transitions up to $j = 16$ within a temperature range of 3--60~K. The results indicate a propensity for rotational transitions involving even changes in $j$ (i.e., even $\Delta j$), which is primarily attributed to the dominance of the $\lambda = 2$ component in the potential energy surface.

Using the close-coupling method, we calculated state-to-state rotationally inelastic cross sections
and rate coefficients for rotational levels up to $j=16$ over the temperature range of 3--60~K. For the transitions investigated, the excitation rate coefficients exhibit a temperature-dependent propensity, with $\Delta j=+1$ transitions favoured at the lowest temperatures and $\Delta j=+2$ transitions becoming dominant as the temperature increases. The crossover temperature increases with the initial rotational quantum number. In contrast, the de-excitation rate coefficients exhibit a persistent $\Delta j=-2$ propensity throughout the investigated temperature range, consistent with the relatively large $V_2(R)$ component of the interaction potential.

Approximate HCCNCH$^+$--H$_2$ collisional rate coefficients were obtained through polarizability and reduced-mass scaling and subsequently employed in non-LTE radiative transfer calculations using RADEX. The lower-$j$ transitions exhibit superthermal excitation at intermediate densities, particularly for the $4\rightarrow3$ transition at $T_{\rm kin}=15$~K. The higher-$j$ transitions, $9\rightarrow8$ and $10\rightarrow9$, require higher H$_2$ densities to approach thermal equilibrium. The collision rate coefficients calculated in this work will be made available via the LAMDA database to facilitate future non-LTE studies of $\mathrm{HCCNCH^+}$ in interstellar space.

\section*{Data availability}
The collisional rate coefficients and the associated molecular data required for the RADEX calculations will be deposited in the Zenodo repository and submitted to the LAMDA database upon acceptance for publication. 

\section*{Acknowledgements}

This research did not receive any specific grant from funding agencies in the public, commercial, or not-for-profit sectors.



\bibliographystyle{mnras}
\bibliography{example} 








\bsp	
\label{lastpage}
\end{document}